\documentclass[a4paper,amsmath,amssymb]{quantumarticle}

\pdfoutput=1

\usepackage{graphicx}	
\usepackage{braket}			
		
\usepackage{xcolor}
\usepackage{hyperref}
\usepackage[capitalize]{cleveref}

\def\T{\mathcal{T}}

\newcommand\beq{\begin{equation}}
\newcommand\eeq{\end{equation}}

\newcommand{\E}[1][]{{\mathcal{E}_{#1}}}

\newcommand{\Nx}{{N_x}}

\usepackage{xcolor}

\newcommand{\bL}[1][]{\bra{L_{#1}}}
\newcommand{\kR}[1][]{\ket{R_{#1}}}

\newcommand{\bp}{\bra{\phi}}
\newcommand{\kp}{\ket{\psi}}

\begin{document}
\title{Solving quench dynamics one sweep at a time: an efficient algorithm for computing expectation values}
\author{Stefano Carignano}
\affiliation{Barcelona Supercomputing Center, 08034 Barcelona, Spain}
\author{Jacopo De Nardis}
\affiliation{Laboratoire de Physique Th\'eorique et Mod\'elisation, CNRS UMR 8089,
CY Cergy Paris Universit\'e, 95302 Cergy-Pontoise Cedex, France}
\affiliation{JEIP, UAR 3573 CNRS, Coll\`ege de France, PSL Research University,
11 Place Marcelin Berthelot, 75321 Paris Cedex 05, France}
\author{Luca Tagliacozzo}
\affiliation{Institute of Fundamental Physics IFF-CSIC, Calle Serrano 113b,
28006 Madrid, Spain}
\affiliation{Quantum Advanced Research Center (QuARC), CSIC, Calle Serrano 113b,
28006 Madrid, Spain}
\begin{abstract}
We present an efficient algorithm for computing time-dependent expectation values of local observables after a global quench in finite and infinite one-dimensional quantum many-body systems. 
We visualize the problem as a two-dimensional tensor network and contract it in the spatial direction, building left and right environments as temporal matrix product states, whose overlap yields the expectation value. 
Rather than compressing these
states independently, we truncate over reduced transition matrices 
that encode information about
the whole network contraction.
By performing successive spatial sweeps, we
iteratively refine the environments through alternating growth and compression.
We benchmark our algorithm on a chaotic Ising chain, where it resolves the slow relaxation of local observables towards their thermal values at evolution times for which state-of-the-art tensor network methods are dominated by truncation errors. Our results demonstrate the potential of observable-dependent tensor network contractions to access dynamical regimes beyond the reach of conventional approaches.

\end{abstract}

\maketitle

\section{Introduction}

Understanding quantum many-body dynamics remains one of the greatest
challenges for classical simulation methods and constitutes a prime
candidate for demonstrating quantum advantage
\cite{lloyd1996,Daley2022,king2025,andersen2025,hartnet2026}.
Over the past few years, however, classical methods based on tensor
networks (TN)
\cite{bridgeman2017,haegemans2017,ran2020,cirac2021,banuls2023review}
have undergone substantial developments, allowing the simulation of
quantum systems over increasingly long times and with unprecedented
accuracy. These developments have opened access to new dynamical
regimes, significantly extending our understanding of quantum many-body
dynamics.

Tensor networks provide representations of exponentially large tensors
in terms of contractions of smaller elementary tensors. Their success
in the context of quantum many-body physics can be traced back to
White's density matrix renormalization group (DMRG) algorithm,
originally developed to describe the ground states of one-dimensional
quantum systems \cite{white1992a}. Subsequent developments in the
context of quantum information revealed the intimate connection
between the efficiency of TN representations and the entanglement
structure of quantum many-body states \cite{vidal2003c}.
This insight paved the way for the development of TN algorithms
for higher-dimensional systems and out-of-equilibrium dynamics
\cite{vidal2004,white2004,daley2004,prosen2007,hartmann2009}.

Conventional TN algorithms for quantum dynamics aim at representing
and evolving many-body wave functions or operators.
Following a global quench, however, the entanglement of evolving
states and operators often grows linearly in time
\cite{calabrese_2005,chiara2006,osborne2006,schuch2008a,lauchli2008,prosen2007}, and
maintaining an accurate representation has an exponential
computational cost. This limitation is commonly referred to as the
entanglement barrier.

An alternative and particularly promising approach is based on the
idea of evolving a system in space rather than in time
\cite{banuls2009,muller-hermes2012}.
The starting point is to represent the dynamics of a $D$-dimensional
quantum system as a $(D+1)$-dimensional tensor network, where time
provides the additional dimension. Such a representation arises
naturally, for instance, from the brick-wall structure obtained by
Trotterizing the time-evolution operator, or more generally from
unitary quantum circuits. Rather than evolving quantum states or
operators in time, one can then introduce temporal states, defined
on an effective Hilbert space whose structure is determined by the
underlying tensor network and whose number of sites grows with the
number of time steps.

In what follows, we focus on the time evolution of one-dimensional
spin chains, for which the computation of expectation values amounts
to contracting a closed two-dimensional tensor network. Starting
from the left and right spatial boundaries of the system, columns
of the network are progressively absorbed into the corresponding
boundary states. This procedure defines an effective spatial
evolution generated by the corresponding transfer matrices. The full contraction
of the network is eventually obtained from the overlap between
the spatially evolved left and right temporal states.

Efficient representations of these temporal states can be sought
using the well-established machinery of matrix product states (MPS).
After the application of each spatial transfer matrix, the resulting
boundary state can be approximated by retaining the dominant
eigenvectors of its reduced density matrices, following the standard
DMRG prescription. The entanglement associated with bipartitions
along the temporal direction, which we refer to as temporal
entanglement, thus characterizes the complexity of representing
these states as temporal matrix product states (tMPS).

This ``transverse contraction'' framework provides a natural
language for studying the dynamics of systems directly in the
thermodynamic limit and establishes fruitful connections with
other theoretical frameworks, such as influence functionals
\cite{ye2021,lerose2021,sonner2021influence}
and process tensors
\cite{strathearn2018efficient,cerezo-roquebrun2025,keeling2026process,taranto2025}.

In many situations, transverse contraction already offers
substantial advantages over conventional time-evolution algorithms
\cite{banuls2009,muller-hermes2012,hastings2015,lerose2023barrier}.
Nevertheless, it does not generically eliminate the entanglement
barrier, and can instead encounter a different one, associated
with temporal entanglement. In particular, temporal entanglement
can exhibit volume-law scaling in chaotic systems \cite{foligno2023,carignano2024rtm},
potentially requiring exponentially growing bond dimensions for
faithful representations of the corresponding tMPS.

\begin{figure}
    \centering
    \includegraphics[width=.45\textwidth]{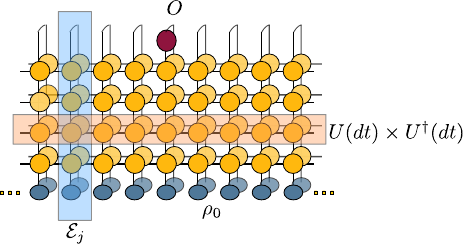}
    \caption{
        Tensor network representation of the time-dependent
        expectation value of a local operator.
        The rows of the network are constructed from the Trotterized
        time-evolution operator in matrix product operator (MPO) form.
        In the folded representation used here, the elementary
        tensors are obtained by combining the forward and backward
        branches of the evolution, associated with $U(dt)$ and
        $U^\dagger(dt)$, respectively. Upon vectorization, this
        corresponds to combining the tensors of $U(dt)$ with their
        complex conjugates. The top boundary of the network is
        contracted with the vectorized local operator $O$ whose
        expectation value we wish to compute, while the bottom
        boundary encodes the initial density matrix $\rho_0$.
        The columns of the network define spatial transfer
        matrices $\E[j]$.
    }
    \label{fig:TN}
\end{figure}

Recent developments in TN methods have explored a complementary
perspective: rather than attempting to faithfully represent the
full quantum state or operator, one can directly target the
expectation values of local observables
\cite{surace2019a,frias-perez2024,taylor2025}.
This shift in perspective opens the possibility of overcoming the
limitations imposed by the entanglement of the individual objects
involved in the computation, whether spatial, temporal, or operator
entanglement.

Within the transverse contraction framework, this idea naturally
leads us to consider directly the tensor network encoding the
expectation value of a local observable, as illustrated in
Fig.~\ref{fig:TN}.
A faithful representation of the left and right temporal states
individually is clearly sufficient to accurately reproduce their
overlap. 
Crucially, however, this is not necessarily required:
the amount of information needed to accurately reproduce their
overlap may be significantly smaller than that required to
represent either of the two states independently.
The relevant question is therefore no longer how much entanglement
is contained in each temporal state, but rather how much information
about the two states must be retained to accurately reproduce
their contraction.

As discussed in detail below, the natural objects for addressing
this question are reduced transition matrices (RTMs), constructed
jointly from the left and right temporal states
\cite{carignano2024rtm}. Unlike the reduced density matrices
associated with the individual temporal states, RTMs are in
general non-Hermitian and can have complex eigenvalues.
Their eigenspectrum therefore does not admit a straightforward
probabilistic interpretation, nor does it directly provide a
truncation prescription analogous to that used for reduced
density matrices. One can nevertheless construct truncation
strategies based on their singular value decomposition (SVD)
\cite{hastings2015,carignano2024rtm}.

These two complementary characterizations of RTMs give rise to
different notions of temporal entropy. On the one hand, their
eigenspectrum defines generally complex-valued ``generalized''
temporal entropies, which establish powerful connections with
quantum field theory
\cite{mollabashi2021pseudo,doi2023timelike,narayan2024notes,carignano2025cft,boucomas2026extractingconformaldataloschmidt}.
On the other hand, their singular value spectrum allows one to
define real-valued SVD entropies, which characterize the singular-value distribution relevant to
SVD-based truncation and can thus provide insight into the complexity
of contracting the underlying tensor network \cite{parzygnat2023svd,li2026}.

While reduced transition matrices provide a natural framework
for identifying the information relevant to the contraction of
a tensor network, exploiting this information in a practical
algorithm poses an additional challenge. The truncation subspace for each temporal state depends on its
complementary environment, which is itself only approximately known. The construction of
efficient representations of the two temporal states therefore
becomes a coupled problem, in which the approximation of each
state depends on the approximation of the other.

In this work, we address this problem by introducing an iterative
tensor network algorithm for computing time-dependent expectation
values of local observables in finite and infinite one-dimensional
quantum systems. The central ingredient of our approach is a joint
compression scheme for the left and right temporal states, based
on the dominant left and right singular vectors of their reduced
transition matrices. By progressively growing and compressing
the two environments through successive sweeps along the spatial
direction, we iteratively refine their representations, allowing
each environment to benefit from the information encoded in the
other. Similar ideas have already been applied to the computation of wavefunction amplitudes of time-evolved states \cite{carignano2025sampled,grassi2026strongsimulation1dquantum} and we generalize these ideas to the computation of local observables with folded networks. In this way, the algorithm directly targets the accuracy
of the final contraction, rather than that of the individual
temporal states. We benchmark our approach on the dynamics of
a chaotic Ising chain, demonstrating significant advantages over
state-of-the-art tensor network algorithms at long evolution times.

\section{The algorithm}

Let us first review the tensor network we need to contract, then 
 our truncation over reduced transition matrices introduced in \cite{carignano2024rtm} (see also \cite{carignano2025itransverse}). We then discuss the drawbacks of such an approach and how a sweeping procedure allows to circumvent them.
 
 In what follows we focus on computing the expectation values on a 1D spin chain of local operators, which we take to be one-site (the extension to bigger operators is straightforward). 
We begin from a product state, perform a Trotter expansion of the time evolution operator and write the various $U(dt)$ as matrix product operators (MPO). We work directly in the folded representation, building tensors representing both forward and backward evolutions \cite{banuls2009}, with a physical dimension $d^2$, with $d$ the local Hilbert space dimension for the system we are considering.
 Exploiting the light-cone structure of the operator due to the Lieb-Robinson velocity $v$, for a given evolution time $T$ we can represent dynamics in the thermodynamic limit by considering a network of width $\Nx \approx 2v T$ with the local operator sitting in the center, so our effective system is always finite.

 We can further employ this light-cone structure to simplify the network by explicitly replacing the tensors outside the cone with identities \cite{frias-perez2022}: this reduces the amount of storage required for the algorithm by working with shorter columns, but does not significantly affect the overall complexity of the contraction. For simplicity, in the following discussion we will work with full-length columns.
 
\begin{figure}                                                                                                                                                   
\begin{center}
\includegraphics[width=.45\textwidth]{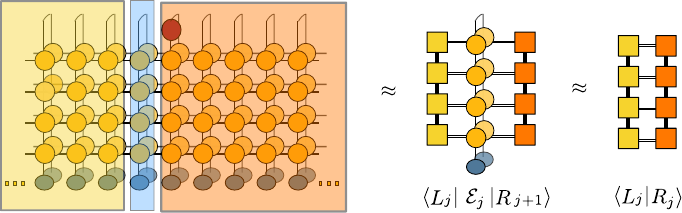} 
\caption{For each site of the spin chain we can identify the transfer matrix $\E[j]$ associated with it and the corresponding left and right environments. We approximate those as temporal MPS $\bL[j]$ and $\kR[j]$ of bond dimension $\chi$, built by applying the transfer matrices of the system to the left and right boundaries. The overlaps $\braket{L_j|R_j}$ give an approximate result for the full network contraction.
 \label{fig:apply} }
\end{center}
\end{figure}

  The problem is then reduced to contracting the finite two-dimensional TN of Fig.~\ref{fig:TN}.
   For each spatial bipartition of the system centered at a given site $j$, we can introduce the temporal states $\bL[j]$ and $\kR[j]$ obtained by contracting the whole network  to the left and the right of it, respectively:  we start from the boundaries of the system and progressively apply columns to them, building the next left and right temporal states, see Fig.~\ref{fig:apply}. 
   
Specifically, the left and right boundaries will be the tMPS $\bL[1]$ and $\kR[\Nx]$. We write the columns, which can be seen as spatial transfer matrices, as matrix product operators (MPO) and label them $\E[j]$, where $j=2,\dots \Nx-1$. We have then 
\beq
\bL[j] =  \bL[1] \prod_{k=2}^{j-1} \E[k]  \,, \qquad \kR[j] = \prod_{k=j}^{\Nx-1} \E[k]  \kR[\Nx]  \,,
\eeq
where our convention here is that $\kR[j]$ includes the $j$-th column. The whole network contraction for each bipartition is then given by $\braket{L_j|R_j}$. In the following we will often refer to the left and right temporal states as environments, since they encode information from the left and right boundaries of the spatial site we are considering.

In order to keep the computational cost under control, a truncation of the left and right states is required. We describe our procedure in the following.

\subsection{Truncating over reduced transition matrices}
\label{sec:truncation}

Start by assuming that we have access to the left and right temporal states at a given bipartition $j$, in MPS form. Our aim here is to find a low-rank representation of both $\bL[j]$ and $\kR[j]$ that best represents the TN contraction. The latter is given by $\braket{O(t)} = \braket{L_j|R_j} \propto {\rm Tr} \, \T^{[j]} $,
where we introduce the transition matrix as
\beq
\T^{[j]} = 
\kR[j]\bL[j] \,.
\eeq
We can now consider temporal bipartitions to build reduced transition matrices (RTM)  $\T_t =  {\rm Tr}_{T-t} \T$,
which will serve as main object for our truncation. Specifically, we compute the singular value decomposition of these matrices, keeping only the largest singular values. Details on how to build the RTMs locally are given in the Appendix. The SVD will provide the necessary isometries for truncating the left and right temporal MPS given a cutoff and a maximum bond dimension.  We rely on singular values instead of eigenvalues (which would be the most natural quantity related to the trace of $\T$), since the reduced transition matrices are explicitly non-hermitian and have in principle a complex spectrum, whereas singular values provide a clear object to truncate on. 

We also recall that the truncation direction is important here: in the more familiar case of eigenvalue decompositions, similar to what happens with reduced density matrices, for a given bipartition A-B, the nonzero eigenvalues of $\T_A = \rm{Tr}_B \T $ will be the same as those of its complementary $\T_B = \rm{Tr}_A \T $. This is not the case for singular value spectra, as in general ${\rm svd}(\T_A) \neq {\rm svd}(\T_B)$. 
For our particular case, RTMs built by partial tracing starting from the operator side have different singular-value spectra compared to those built from the initial state side: the most striking difference comes when no operator is inserted in the network, which then reduces simply to $\braket{\psi(t)|\psi(t)} = 1$. In this case, partial tracing from the operator side leads to the cancellation of all unitaries with their conjugates, leaving a trivial rank-1 structure and just one singular value. A truncation starting from the initial state instead would be completely blind to this effect, being effectively operator-agnostic, and return a non-trivial SV spectrum. This latter recipe is at the basis of the "hybrid" algorithm proposed in \cite{hastings2015}, truncating on an RTM built from half of the network with its mirror image, that has been employed recently to successfully perform light-cone simulations up to intermediate times \cite{frias-perez2022}\footnote{We will compare our method with the light-cone approach in more detail in Appendix~\ref{sec:cone}}

The spirit of our algorithm is different: we want to focus on the exact TN we need to contract, so that the operator has a central role, motivating us to start truncating from its side (ie. from late times). This recipe is also what allows to connect the SVD-RTM based truncation with the temporal growth of operator entanglement when considering expectation values of local operators \cite{carignano2024rtm}.

Having set up the basic truncation for left and right vectors, we now move on to the full network contraction. Our algorithm based on RTM always requires a left vector to be truncated together with its right counterpart: this immediately poses a problem, as in order to truncate eg. the $\bL[2] = \bL[1] \E[2] $ state, we would need the corresponding $\kR[2]$ built from the (exponentially costly) contraction of $\Nx-2$ MPOs to the right boundary MPS. Starting from the other side would run into the same problem, as the RTM truncation always needs the two partners to work, and at least one of the two cannot be computed exactly for large systems. 

A first option to work around this limitation would be to first build left and right environments independently, by performing two separate truncations over their reduced density matrices $\rho_L = \ket{L}\bra{L}$ and $\rho_R$, as done in standard MPS algorithms. In this case, the size of the tensors to be kept for a faithful representation would be dictated by temporal entanglement, which is still expected to grow linearly in chaotic systems \cite{foligno2023}. In what follows, we instead try to circumvent this issue by still focusing on RTM truncation, introducing a sweeping algorithm.

\subsection{Sweeps}

\begin{figure}
\begin{center}
\includegraphics[width=.45\textwidth]{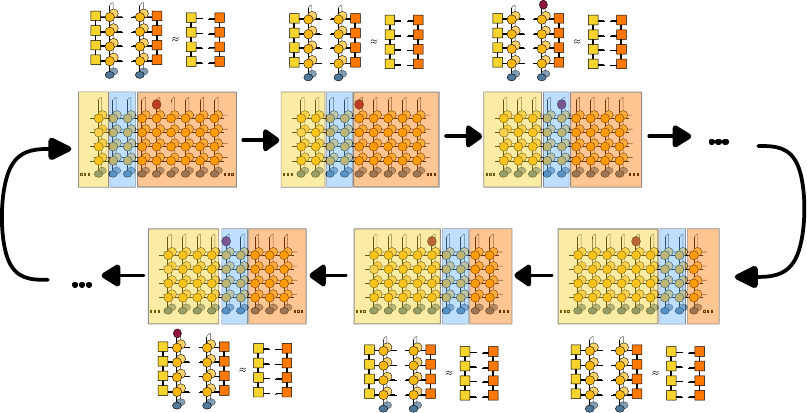} 
\caption{Visualization of our algorithm with two-column updates. We sweep across the system, from the left to the right boundary, then from right to left, for each site $j$ we build an updated pair of environments $\bL[j], \kR[j]$ by truncating over the reduced transition matrix built from $\bL[j] \E[j]$ and  $\E[j+1] \kR[j+2]$. As we sweep across the system, the overlaps between the environments provide an increasingly better approximation for the full network contraction. We stop when we reach convergence in our environments (see main text).
 \label{fig:sweeps} }
\end{center}
\end{figure}

Here we adapt the sweeping algorithm introduced in \cite{carignano2025sampled} to our case of a TN associated with the expectation value of a local operator.
 We represent it schematically in Fig.~\ref{fig:sweeps}.
We begin with a set of $N_x$ pairs of left and right environments $\lbrace\bL[j]$,  $\kR[j] \rbrace$, with bond dimension $\chi$: their initial values are not important, as long as they are not pathologically orthogonal to our final solution. For practical purposes, they can be initialized using the light-cone algorithm of \cite{frias-perez2022}. 
We then proceed in an iterative way by sweeping through the network from left to right and back several times, reconstructing all left and right environments. We work with two types of updates:

\begin{itemize}
\item One-column updates: for a given $\bL[j]$ and $\kR[j+1]$, we build and truncate over the RTM 
$\T^{[j+1]} = \kR[j+1] \bra{L_j \E[j]} $ to obtain a new $\bL[j+1]$ (the same can be done for a right update).
This kind of update is limited by the fact that the bond dimension of $\bL[j+1]$ is limited by the one of the $\kR[j+1]$ partner, given that the $\T^{[j+1]}$ is rectangular with sizes $\chi d^2 \times \chi$ (and thus can have at most $\chi$ non vanishing SV) \footnote{We could see some analogy with a "one-site" DMRG update, where the bond dimension of an MPS is not allowed to grow.}. Clearly this limitation is lifted if we consider 
\item Two-column updates: here we start from $\bL[j]$ and $\kR[j+2]$ and build an updated  $\bL[j+1]$ from the RTM
 $\T^{[j+1]} = \ket{\E[j+1] R_{j+2}} \bra{L_j \E[j]} $. In this case, the RTM is a square $(\chi d^2)\times(\chi d^2)$ matrix, so the rank for the updated MPS can grow from the original $\chi$ up to $\chi d^2$ if necessary, allowing to explore a bigger subspace. The obvious drawback is a bigger computational cost.
 \end{itemize}
 
 With these elements at hand, we proceed as follows: starting from the left, we sweep back and forth across the system performing two-column updates to let the bond dimension of the left and right environments grow. In the first few steps the truncation partners will not be the correct ones, but we can still hope (and we numerically observe) that they gradually improve through the repeated application of the spatial transfer matrices and subsequent truncations. When this happens, the environments eventually start converging to their finite bond value, which our benchmarks suggest to faithfully represent the full network contraction. After having reached our target bond dimension, we can switch to cheaper one-column updates to further refine the result. We can track the convergence of the method by looking at the contractions $\braket{O}_j = \braket{L_j|R_j}$ across the various spatial bipartitions of the system: they typically converge after a few sweeps to approximately the same value, with small deviations among themselves.
 
  In fact, we can usually treat the deviation between the $\braket{O}_j$ as a measure of whether the maximum bond dimension allowed is sufficient for a faithful representation of the network: when it is too small, we typically observe a discrepancy between the overlaps computed in the left half of the system and those of the right half. We can understand this as an insufficient rank of the MPS, leading to a bad representation of the partner environments towards the end of the sweeps, and consequently as an inconsistent resulting overlap between small and large $j$ \cite{carignano2025sampled,grassi2026strongsimulation1dquantum}. 
In what follows, we will simply consider our sweeps converged when a deviation of $5\cdot10^{-3}$ within a given sweep and from one sweep to the next is reached, deferring a detailed convergence analysis to future work. In practice, the algorithm converges close to this precision within a few (4-8) sweeps.

 
 \section{Numerical results}
 
 We now showcase the results of our RTM sweeping-based method for computing expectation values, comparing with other standard MPS methods. We tested numerous models obtaining good results throughout, here we focus on the Ising model 
  \beq
 H = - \sum_i \left[ X_iX_{i+1} + g Z_i + h X_i \right] \,,
 \eeq
where $X$ and $Z$ are Pauli matrices,
 and show two paradigmatic examples: an integrable case ($g=0.7, h=0$) and a chaotic one ($g=1.05, h=0.5$), the latter providing a tough challenge for traditional TN methods.
We quench from a product $\ket{\uparrow_z}$ state and compute expectation values in the thermodynamic limit. We use a timestep $dt=0.1$ and a second-order prescription for the time evolution operator.

\begin{figure}                         
\begin{center}
\includegraphics[width=.48\textwidth]{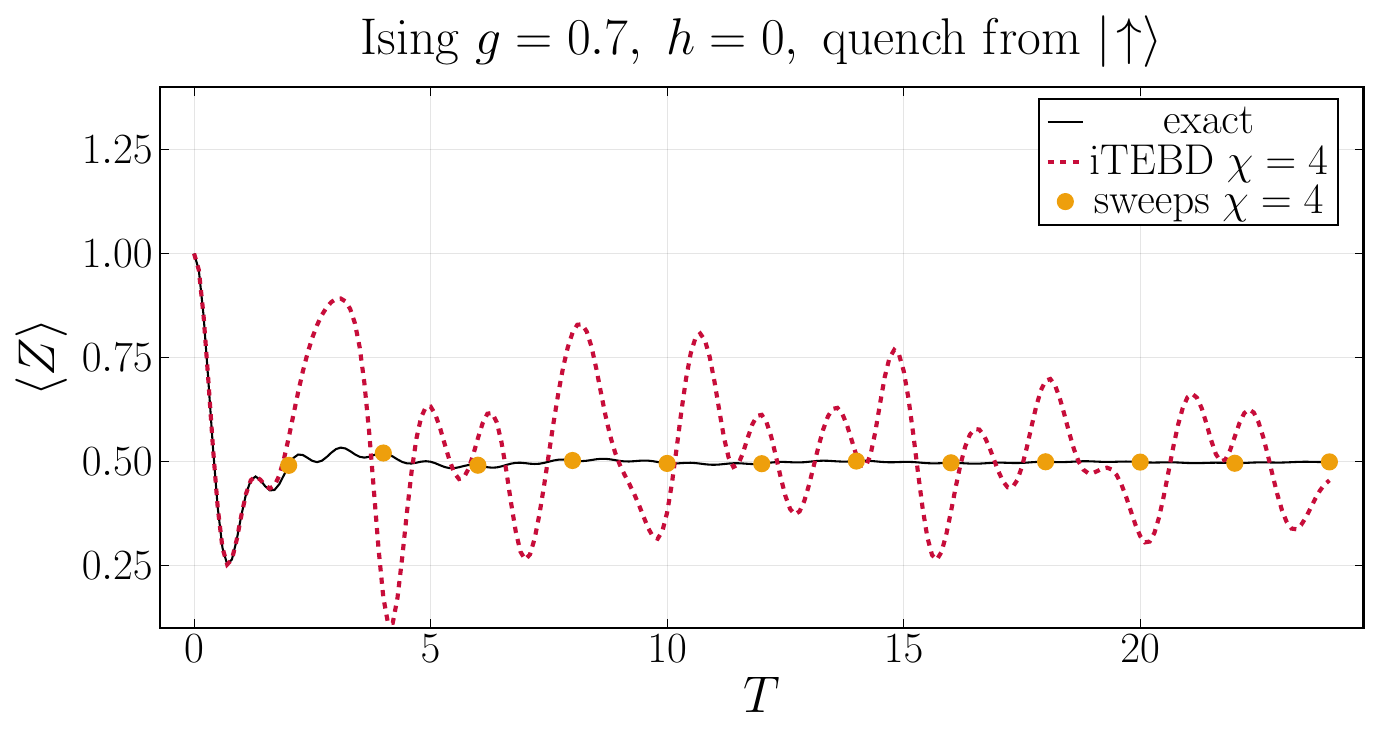} 
\includegraphics[width=.48\textwidth]{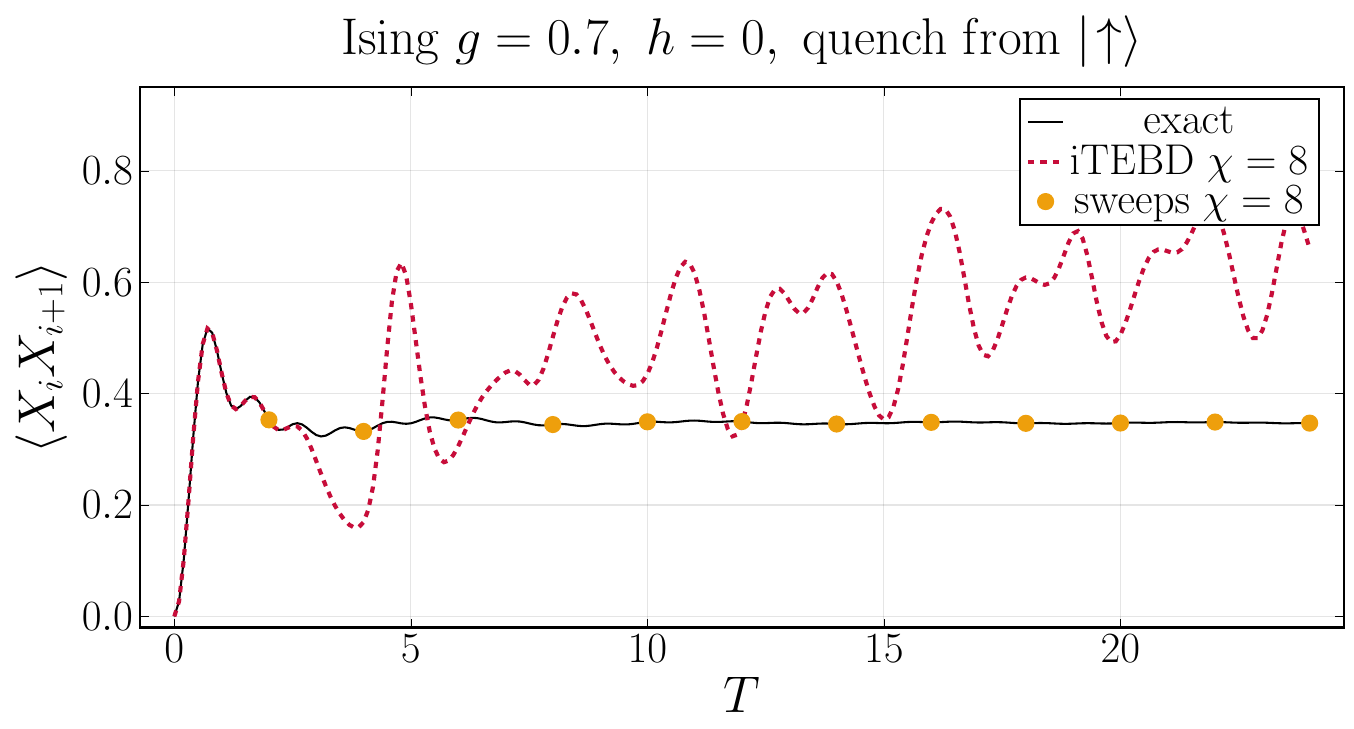}  
\caption{Expectation values $\braket{Z}$ (top) and $\braket{XX}$ (bottom) for the integrable Ising model. Our method (orange dots) reproduces the correct expectation value up to long times with a limited bond dimension, matching the results based on operator evolution, whereas a method based on evolving the initial wave function requires much larger bond dimensions. 
 \label{fig:ev_int} }              
\end{center}
\end{figure}

We begin by showing in Fig.~\ref{fig:ev_int} our results for the integrable model, to see how our method connects with operator evolution. In this case, we know that certain operators are easily represented with a small fixed bond dimension, $Z$ and $XX$ in particular, as they can be mapped to fermion bilinears \cite{hartmann2009,prosen2007,prosen2007b}. As expected \cite{carignano2024rtm}, with our transverse machinery we are able to faithfully represent these expectation values with a very small bond dimension, something which is out of reach for standard methods based on evolving the full quantum state.

\begin{figure}                       
\begin{center}
\includegraphics[width=.48\textwidth]{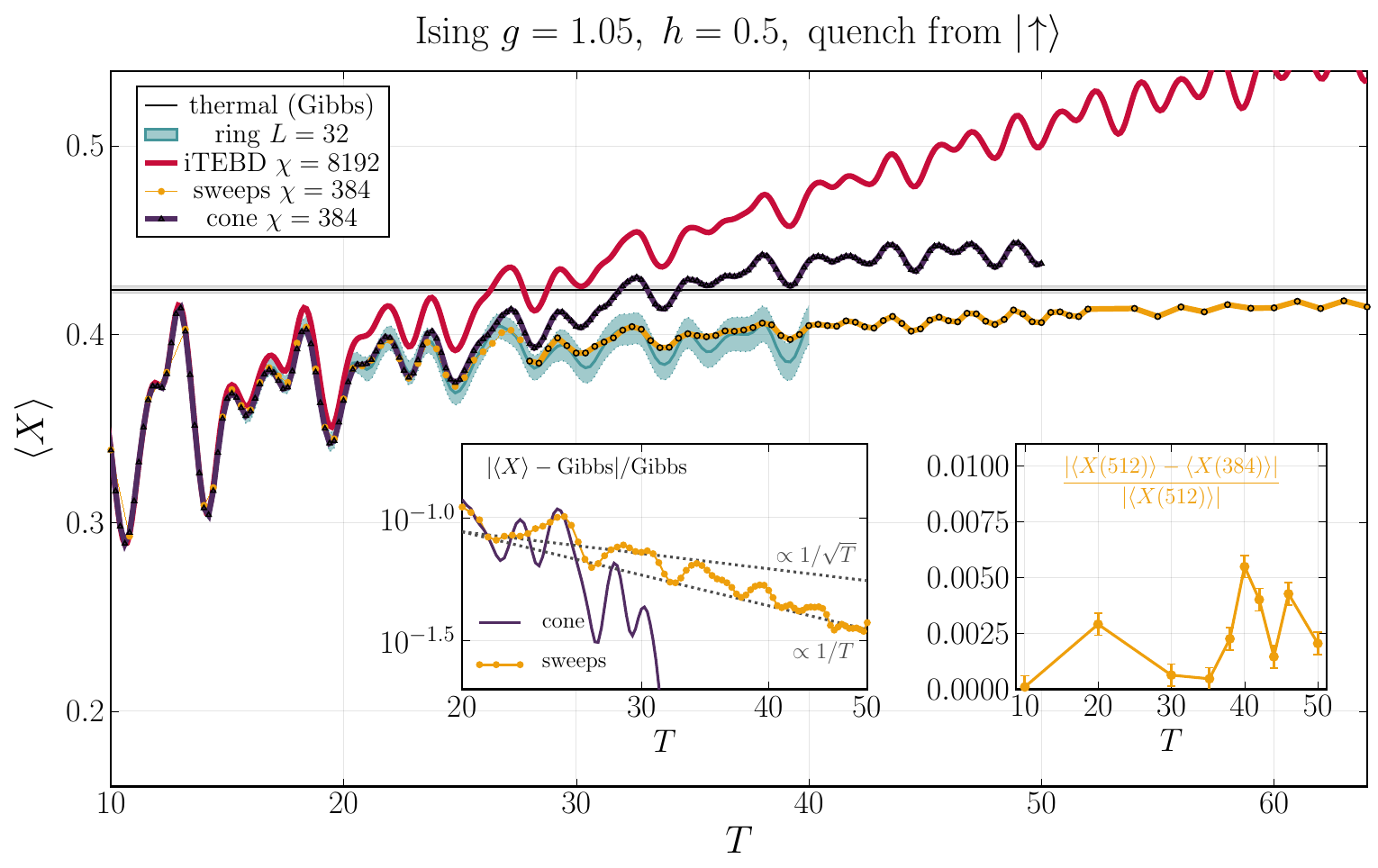} 
\includegraphics[width=.48\textwidth]{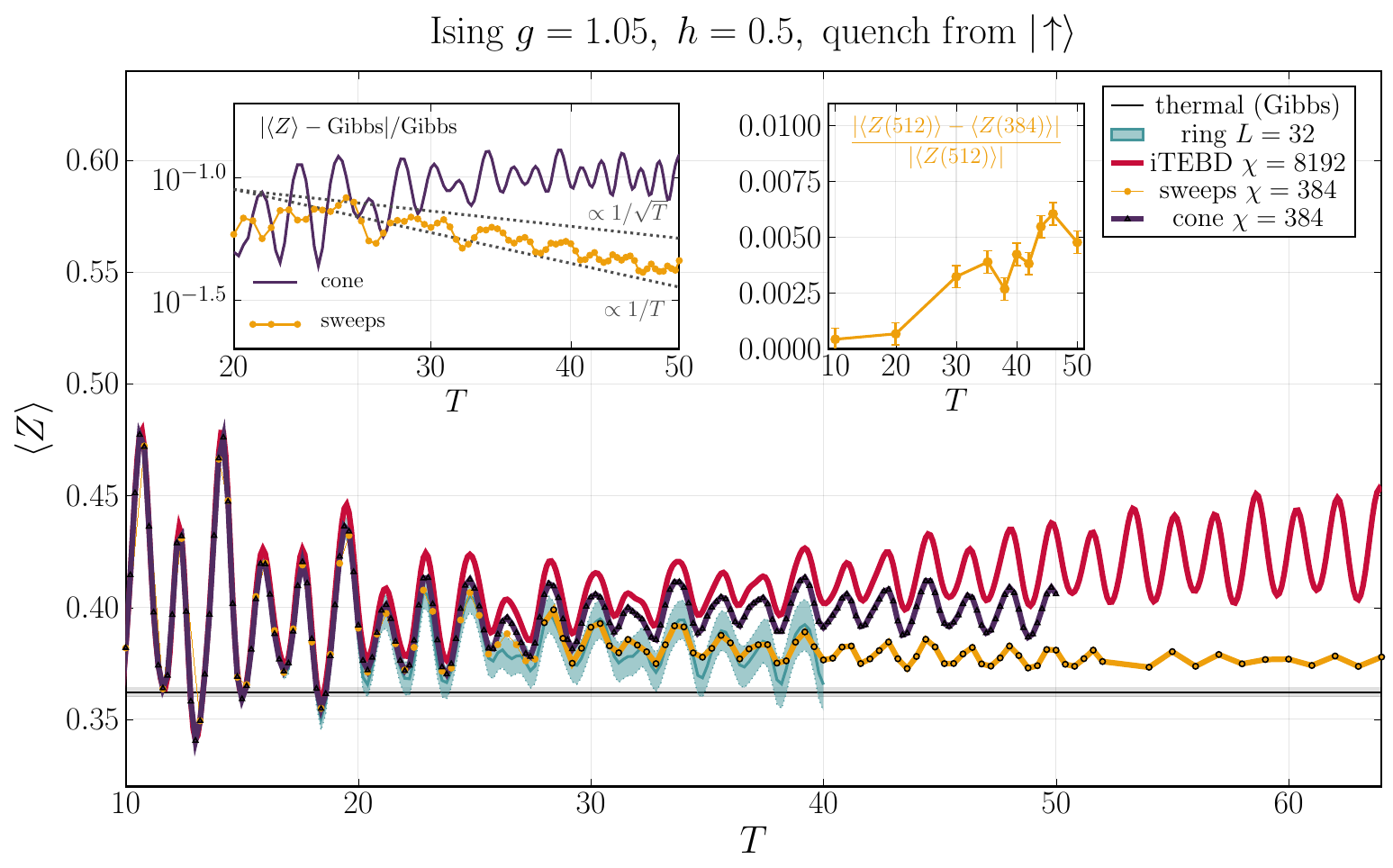} 
\caption{Expectation values for the chaotic Ising model using different methods: iTEBD (red line) at large bond dimension, the light-cone method with the truncation of \cite{hastings2015,frias-perez2022} (purple), and our sweeps (orange), both for a bond dimension $\chi=384$ . For comparison, we also plot the exact diagonalization results for a periodic ring of 32 sites (light blue), with an error band estimating the effects due to wrap-arounds, and the Gibbs thermal reference (black). At $\chi=384$ our method converges towards the thermal value, while all others drift. In the left insets we show the approach to the thermal value, comparing with a $1/T$ and $1/\sqrt{T}$ slopes, while in the right ones 
we show the deviations in our sweeps results when the RTM bond dimension is further increased to $\chi=512$.
 \label{fig:ev_ni} }                   \end{center}
\end{figure}

After this first check,
we now move on to the non-integrable case, where operator-based evolutions also struggle. Our results are in Fig.~\ref{fig:ev_ni}: we plot data for iTEBD, the light-cone method using the algorithm proposed in \cite{hastings2015}, and our sweeping method. 

As a reference for the long-time behavior, we plot the thermal value associated with the temperature of the initial state, taking into account the finite $dt$ and including an $\mathcal{O}(dt^2)$ error band related to its extrapolation.

 At intermediate times, iTEBD begins drifting away from the thermal value, with a very slow convergence in bond dimension.
The state of the art light-cone method fares better for a relatively moderate bond dimension $\chi=384$, but it also begins to drift away beyond $T\approx 30$. Our RTM sweeping method at $\chi=384$ on the other hand keeps approaching the thermal value for all the times we tested: convergence in bond dimension was also verified by checking that raising it to $\chi=512$ does not significantly change the results (see figure inset).

\begin{figure}
\begin{center}
\includegraphics[width=.48\textwidth]{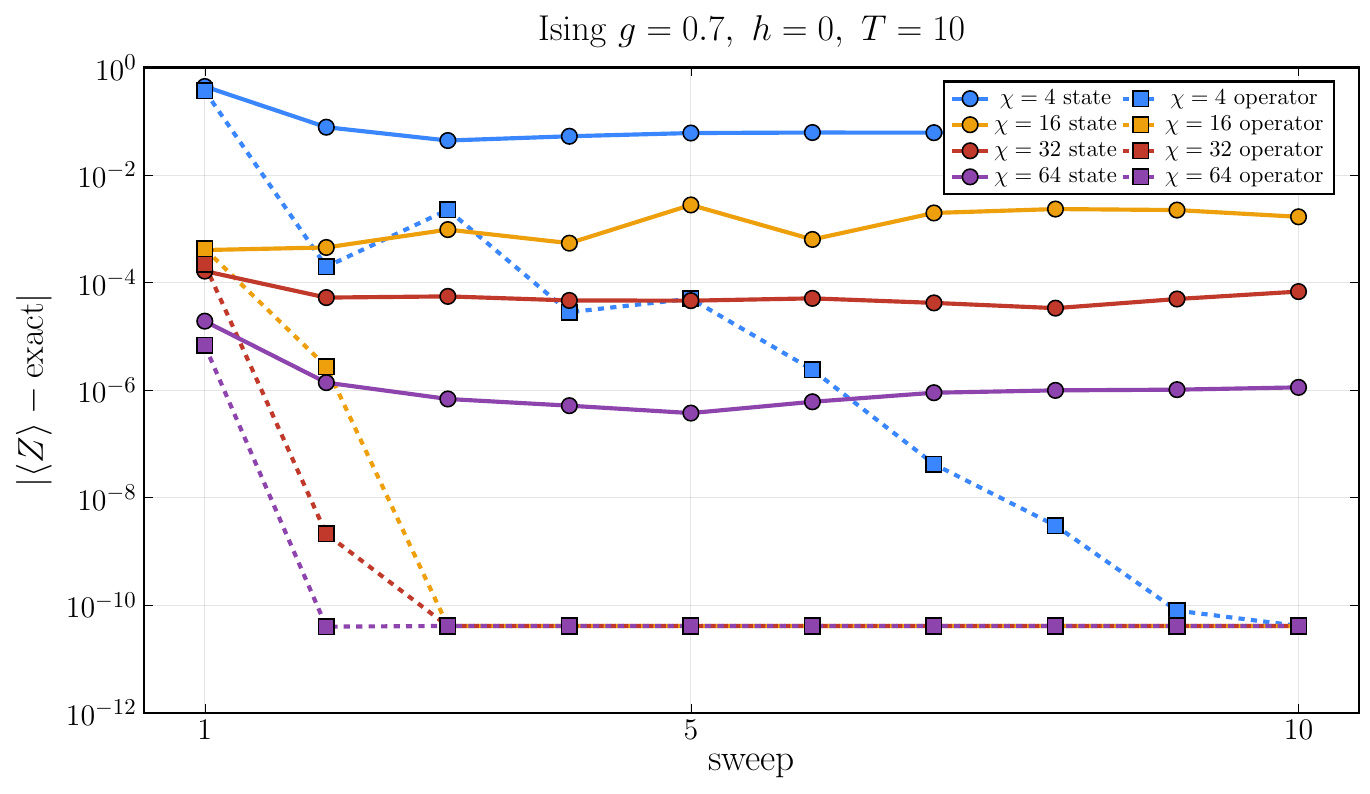}
\includegraphics[width=.48\textwidth]{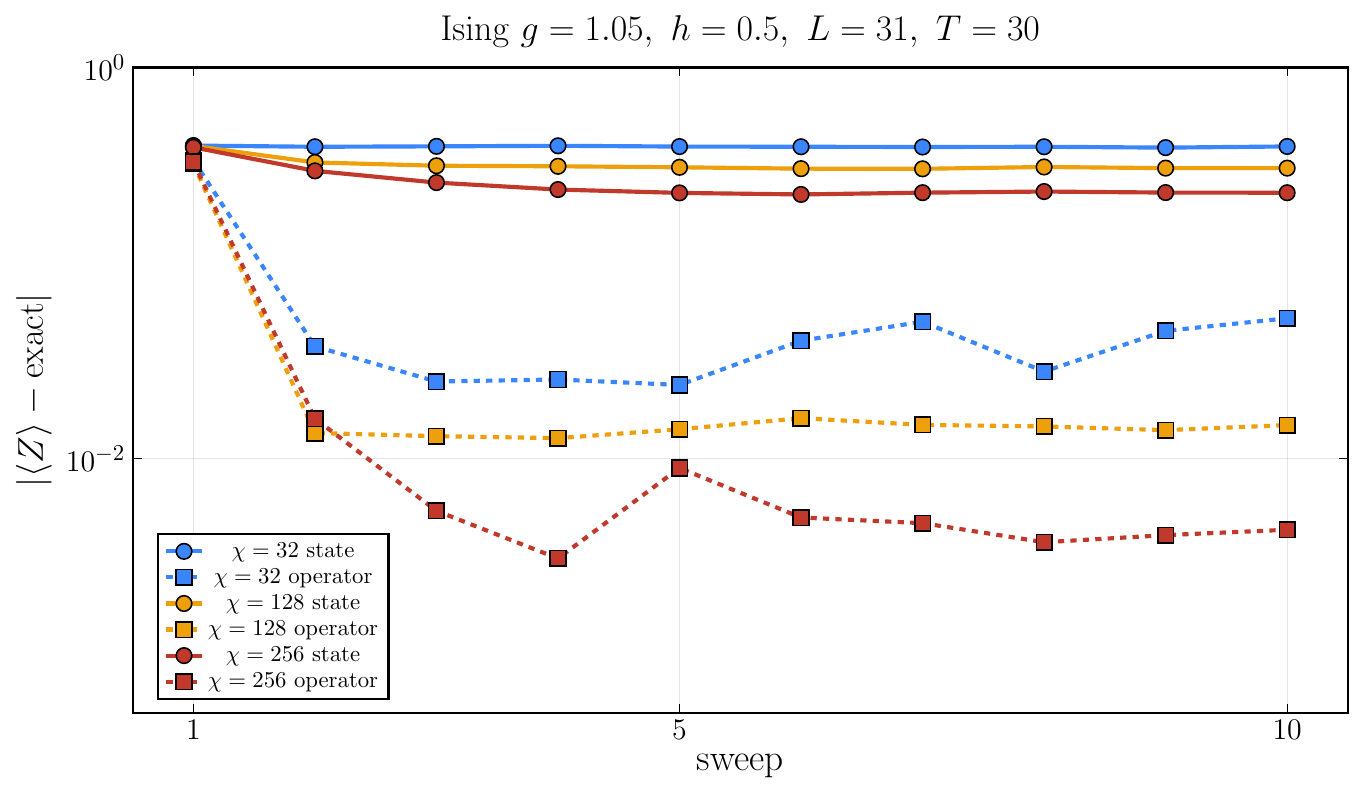}
\caption{Convergence of the sweeps for the expectation value of $\braket{Z}$ to the exact value for different bond dimensions $\chi$, comparing truncation from the operator (dashed lines) vs. the state side (solid lines). Top: integrable case, $T=10$: when truncating from the operator side, the algorithm converges to the exact result for all $\chi \ge 4$ considered: enlarging the virtual space simply makes the sweeps converge faster. The truncation from the initial state on the other hand converges much more slowly with $\chi$. Bottom: Non-integrable case ($T=30$), computed on a finite system of $N_x=31$ sites in order to have an exact reference: here the state truncation also converges very slowly with $\chi$, while the operator side for the same bond dimension is much closer to the exact value.  We can see that the first few sweeps improve the precision significantly, before settling to an oscillatory behavior around an almost constant value. 
\label{fig:convsweep}
}     
\end{center}
\end{figure}

  We expect corrections due to Trotter error to be small compared to the discrepancies we are seeing here: as a cross-check, we also ran an iTDVP calculation for $\chi=4096,dt=0.05$ and found a similar behavior to the iTEBD curve, with the same type of drift starting at intermediate times.

 As a further support for the reliability of our result, we also show exact evolution results for the same Trotterized network on a finite periodic ring of $L=32$: this setup should tame effects from rebounds at the system boundaries, but will still exhibit wrap-around contributions. We  account for those by adding an error band given by the difference between the results for $L=30$ and $L=32$. The ring curve follows our RTM data closely for all times where it is reliable, while all other methods deviate early from it. 

Remarkably, at long evolution times, the errors introduced by conventional truncation schemes become larger than the deviations of the observables from their thermal values, effectively obscuring the physical relaxation process. Our observable-dependent truncation allows us instead to resolve this slow approach to equilibrium over a substantially extended time window.


Our results are consistent with (and partly extend) the weak-thermalization picture of previous works\footnote{Our quench from $\ket{\uparrow}$ corresponds to the state $\ket{X-}$ of \cite{Banuls2011}, 
with $\beta=0.44$, above the value $\beta\approx0.35$ at which they find weak thermalization for rotated states.}.
We find a dominant oscillation at a frequency $\omega\approx 3.5$, slightly below the zero-momentum single-quasiparticle gap $\Delta$ = 3.64, 
 and decaying exponentially, similar to \cite{Lin2017}.
We show the approach to the thermal values in the corresponding insets of Fig.\ref{fig:ev_ni}.
The slow drift of the mean towards the thermal value is not easily explained by energy diffusion: although it resembles $t^{-1/2}$, its amplitude is much larger than predicted with an independently measured diffusion constant. This is consistent with slow non-hydrodynamic operators \cite{Kim2015}.

The importance of incorporating information about the observable in the truncation can be appreciated by comparing the results obtained when sweeping with the two different directions of temporal truncation discussed in Sec.~\ref{sec:truncation}, as shown in Fig.\ref{fig:convsweep}.
For the integrable model, at $T=10$ and $\chi=4$, truncating from the initial-state side yields a relative error of approximately $0.2$, compared to $10^{-10}$ when truncating from the operator side, even after convergence of the sweeps in both cases.
The improvement of incorporating the information of the observable in the truncation in the non-integrable case is less dramatic than in the integrable case but remains significant.

\begin{figure}
\begin{center}
\includegraphics[width=.48\textwidth]{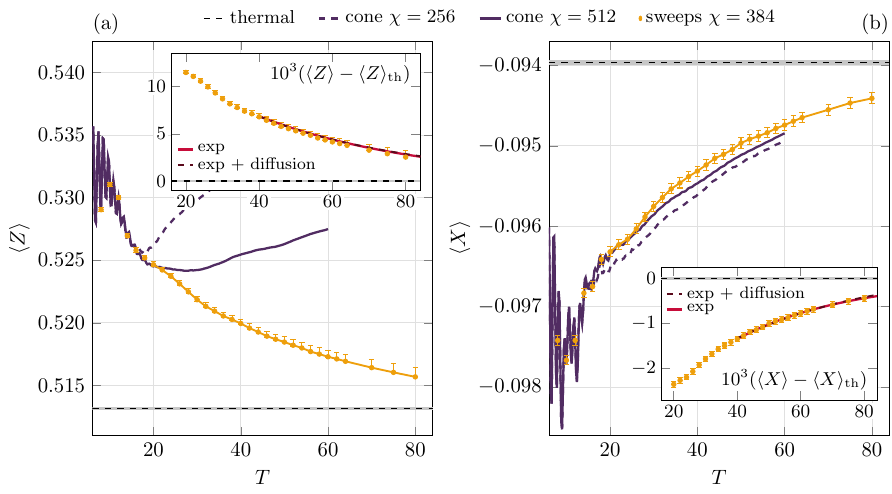} 
\caption{Quench from $\ket{\uparrow_z}$ at $g=-1.05$, $h=0.5$, equivalent to the $\ket{X+}$ quench of \cite{Banuls2011}. Expectation values of (a) $Z$ and (b) $X$ from our RTM sweeps at $\chi=384$ (orange) and from the light cone method at $\chi=256$ and $512$ (dashed and solid purple lines), all with $dt=0.1$. The dashed black line is the thermal value at the energy of the initial state, computed for the same $dt$, and the thin gray band is its estimated uncertainty. 
Insets: difference between the sweeps data and the thermal value, together with fits to the points for $T\geq 40$: a single exponential (solid red), and an exponential plus a diffusive tail $\propto T^{-1/2}$ whose amplitude is fixed to an independent hydrodynamic estimate (dashed dark red). The two fits nearly coincide in the range shown. 
Error bars are an estimate of the distance from the $\chi\to\infty$ result (approximately $95\%$ interval), obtained by modeling the differences between sweeps results at bond dimensions $128\leq\chi\leq 512$, and include the residual fluctuations between sweeps.
For $Z$ they are asymmetric because increasing $\chi$ systematically raises the result, and the fits use the center of each error bar. 
 \label{fig:ev_bcm} }
\end{center}
\end{figure}
As an additional showcase of our method, we also consider the same non-integrable Ising model with the opposite sign of the transverse field, $g=-1.05$, $h=0.5$, starting again from $\ket{\uparrow_z}$. Since conjugating with $\prod_i X_i$ maps $g\to -g$, this is equivalent to quenching $\ket{\downarrow_z}$ with the Hamiltonian used above. In this setup, the initial state lies close to the upper edge of the spectrum, at an effective inverse temperature $\beta\approx-0.72$. No thermalization was observed for this case in \cite{Banuls2011} within the accessible times. Whether this reflects a genuine absence of thermalization or just a very slow one was left open there and in \cite{Lin2017}, and to the best of our knowledge the question has not been settled since. Our results, shown in Fig.~\ref{fig:ev_bcm}, support the second scenario: both observables keep approaching their thermal values. For $T\gtrsim 40$ the approach is well described by a single exponential with a decay time $\tau\approx 35$--$45$, much longer than the microscopic time scales, as could be expected in the presence of almost conserved local operators \cite{Kim2015}. A purely diffusive decay $\sim 1/\sqrt{T}$ does not describe well our data, but adding to the exponential a tail with the amplitude we estimate from hydrodynamics also gives a good fit. At later times the two forms differ by amounts comparable to our truncation errors, so that we cannot establish or exclude the presence of such a tail.

 \section{Conclusions}
 
  In this work, we presented a tensor network algorithm to efficiently compute expectation values of local operators for one-dimensional chains, based on the truncation of the 2D tensor network associated with the dynamical evolution of the system. The basic ingredients are boundary temporal MPS encoding partial spatial contractions of the system, which are built in a sweeping way with a truncation aimed at preserving their overlap, until convergence is reached. This method was already successfully applied for the calculation of time-dependent amplitudes \cite{carignano2025sampled}, and here we show that it can also efficiently compute expectation values, as long as the truncation is performed starting from the operator side. The code is implemented in the publicly available \verb|ITransverse.jl| library \cite{carignano2025itransverse}.
 Our method can represent with a moderate bond dimension the correct behavior of expectation values and their relaxation to thermal values for long times even in a challenging chaotic system, where other methods proposed in the literature fail. 
 The convergence in bond dimension obtained at long times is suggestive of a sub-exponential scaling related to finite-precision determination of expectation values for local operators, similarly to the case of wavefunction amplitudes \cite{grassi2026strongsimulation1dquantum} and to what has been predicted in dual unitary circuits \cite{li2026}. It suggests that the information required to compute local expectation values may be considerably smaller than that required to faithfully represent the individual temporal environments. Understanding the conditions under which this separation occurs and establishing quantitative bounds relating the truncation of reduced transition matrices to the accuracy of the resulting expectation values remain important open questions that we will address in future work.
 
It is becoming increasingly clear that methods based on transition matrices are a very promising direction not only for studying the dynamics of one-dimensional quantum many-body systems, but also for the generic contraction of 2D tensor networks. An example which employs a very similar sweeping procedure to ours was recently proposed in \cite{woolls2026matrixproductbeliefpropagation}. Both problems share many common aspects, most notably the challenge of finding an optimal truncation over non-hermitian and non-normal objects, and we believe that many methods from one side can be successfully employed for the other.

While finalizing this paper, we also discovered that our algorithm has been already used to cross-check the results of a quantum computer simulation of the dynamics of the Fermi-Hubbard model, finding excellent agreement at small computational cost \cite{ouyang2026fast}.

\section*{Author contributions}
SC and LT ideated the sweeping algorithm.
SC developed the original code, low-level optimizations were performed with the help of Anthropic Claude Opus 5 and checked for correctness by the authors. All authors contributed to the writing of the manuscript.  

\section*{Acknowledgements}
We thank Mari Carmen Bañuls, Guglielmo Lami, Aleix Bou Comas, Francois Payn, Esperanza Lopez, and Sergio Cerezo-Roquebrun for useful discussions.
We
acknowledge funding from the project PID2023-151384NB-I00 funded by
35
MICIU/AEI/10.13039/501100011033 and by ERDF, EU. S.C. acknowledges
his AI4S fellowship within the “Generación D” initiative by Red.es, Ministerio
para la Transformación Digital y de la Función Pública, for talent attraction
(C005/24-ED CV1), funded by NextGenerationEU through PRTR.
LT acknowledges support from the Proyecto Sinérgico CAM Programa TEC-2024/COM-84 QUITEMAD-CM; the CSIC Research Platform on Quantum Technologies PTI-001; the grant PID2024-160172NB-I00 funded by MICIU/AEI/10.13039/501100011033 and by FEDER/UE. J.D.N. acknowledge support from the European Research Council (ERC)
Starting Grant No.~101042293 (HEPIQ) and the Agence Nationale de la
Recherche (ANR) under grant ANR-22-CPJ1-0021-01.
\bibliographystyle{quantum}
\bibliography{biblio_sweeps}

@article{andersen2025,
  title = {Thermalization and Criticality on an Analogue--Digital Quantum Simulator},
  author = {Andersen, T. I. and others},
  year = 2025,
  month = feb,
  journal = {Nature},
  volume = {638},
  number = {8049},
  pages = {79--85},
  publisher = {Nature Publishing Group},
  issn = {1476-4687},
  doi = {10.1038/s41586-024-08460-3},
  urldate = {2026-05-15},
  copyright = {2025 The Author(s)},
  langid = {english}
}

@article{calabrese_2005,
  title = {Evolution of Entanglement Entropy in One-Dimensional Systems},
  author = {Calabrese, Pasquale and Cardy, John},
  year = 2005,
  journal = {Journal of Statistical Mechanics: Theory and Experiment},
  volume = {2005},
  number = {04},
  pages = {P04010},
  issn = {1742-5468},
  doi = {10.1088/1742-5468/2005/04/P04010},
  urldate = {2018-08-29},
  langid = {english}
}

@article{chiara2006,
  title = {Entanglement Entropy Dynamics of {{Heisenberg}} Chains},
  author = {Chiara, Gabriele De and Montangero, Simone and Calabrese, Pasquale and Fazio, Rosario},
  year = 2006,
  journal = {Journal of Statistical Mechanics: Theory and Experiment},
  volume = {2006},
  number = {03},
  pages = {P03001},
  issn = {1742-5468},
  doi = {10.1088/1742-5468/2006/03/P03001},
  urldate = {2018-09-13},
  langid = {english}
}

@article{cirac2021,
  title = {Matrix {{Product States}} and {{Projected Entangled Pair States}}: {{Concepts}}, {{Symmetries}}, and {{Theorems}}},
  shorttitle = {Matrix {{Product States}} and {{Projected Entangled Pair States}}},
  author = {Cirac, Ignacio and {Perez-Garcia}, David and Schuch, Norbert and Verstraete, Frank},
  year = 2021,
  month = dec,
  journal = {Reviews of Modern Physics},
  volume = {93},
  number = {4},
  eprint = {2011.12127},
  primaryclass = {quant-ph},
  pages = {045003},
  issn = {0034-6861, 1539-0756},
  doi = {10.1103/RevModPhys.93.045003},
  urldate = {2025-12-09},
  archiveprefix = {arXiv}
}

@article{daley2004,
  title = {Time-Dependent Density-Matrix Renormalization-Group Using Adaptive Effective {{Hilbert}} Spaces},
  author = {Daley, A. J. and Kollath, C. and Schollw{\"o}ck, U. and Vidal, G.},
  year = 2004,
  journal = {Journal of Statistical Mechanics: Theory and Experiment},
  volume = {2004},
  number = {04},
  pages = {P04005},
  issn = {1742-5468},
  doi = {10.1088/1742-5468/2004/04/P04005},
  urldate = {2018-01-28},
  langid = {english}
}

@article{frias-perez2024,
  title = {Converting {{Long-Range Entanglement}} into {{Mixture}}: {{Tensor-Network Approach}} to {{Local Equilibration}}},
  shorttitle = {Converting {{Long-Range Entanglement}} into {{Mixture}}},
  author = {{Fr{\'i}as-P{\'e}rez}, Miguel and Tagliacozzo, Luca and Ba{\~n}uls, Mari Carmen},
  year = 2024,
  month = mar,
  journal = {Physical Review Letters},
  volume = {132},
  number = {10},
  pages = {100402},
  publisher = {American Physical Society},
  doi = {10.1103/PhysRevLett.132.100402},
  urldate = {2024-09-12}
}

@article{haegemans2017,
  title = {Diagonalizing Transfer Matrices and Matrix Product Operators: A Medley of Exact and Computational Methods},
  shorttitle = {Diagonalizing Transfer Matrices and Matrix Product Operators},
  author = {Haegeman, Jutho and Verstraete, Frank},
  year = 2017,
  month = mar,
  journal = {Annual Review of Condensed Matter Physics},
  volume = {8},
  number = {1},
  eprint = {1611.08519},
  pages = {355--406},
  issn = {1947-5454, 1947-5462},
  doi = {10.1146/annurev-conmatphys-031016-025507},
  urldate = {2017-11-27},
  archiveprefix = {arXiv}
}

@misc{hartnet2026,
  title = {Fast, Accurate, High-Resolution Simulation of Large-Scale {{Fermi-Hubbard}} Models on a Digital Quantum Processor},
  author = {Hartnett, Gavin S. and Najafi, Khadijeh Sona and Khindanov, Aleksei and Liao, Haoran and Schutzman, Michael and Hush, Michael R. and Biercuk, Michael J. and Baum, Yuval},
  year = 2026,
  month = may,
  journal = {arXiv.org},
  urldate = {2026-11-25},
  eprint = {2605.04025}
}

@article{bridgeman2017,
  title = {Hand-Waving and {{Interpretive Dance}}: {{An Introductory Course}} on {{Tensor Networks}}},
  shorttitle = {Hand-Waving and {{Interpretive Dance}}},
  author = {Bridgeman, Jacob C. and Chubb, Christopher T.},
  year = 2017,
  month = jun,
  journal = {Journal of Physics A: Mathematical and Theoretical},
  volume = {50},
  number = {22},
  pages = {223001},
  issn = {1751-8113, 1751-8121},
  doi = {10.1088/1751-8121/aa6dc3},
  urldate = {2017-11-27}
}

@article{ye2021,
  title = {Constructing {{Tensor Network Influence Functionals}} for {{General Quantum Dynamics}}},
  author = {Ye, Erika and Chan, Garnet Kin-Lic},
  year = 2021,
  month = jul,
  journal = {The Journal of Chemical Physics},
  volume = {155},
  number = {4},
  eprint = {2101.05466},
  primaryclass = {physics, physics:quant-ph},
  pages = {044104},
  issn = {0021-9606, 1089-7690},
  doi = {10.1063/5.0047260},
  urldate = {2023-05-26},
  archiveprefix = {arXiv}
}

@article{schuch2008a,
  title = {Entropy {{Scaling}} and {{Simulability}} by {{Matrix Product States}}},
  author = {Schuch, Norbert and Wolf, Michael M. and Verstraete, Frank and Cirac, J. Ignacio},
  year = 2008,
  month = jan,
  journal = {Physical Review Letters},
  volume = {100},
  number = {3},
  pages = {030504},
  publisher = {American Physical Society},
  doi = {10.1103/PhysRevLett.100.030504},
  urldate = {2026-11-25}
}

@article{king2025,
  title = {Beyond-Classical Computation in Quantum Simulation},
  author = {King, Andrew D. and others},
  year = 2025,
  month = apr,
  journal = {Science},
  volume = {388},
  number = {6743},
  pages = {199--204},
  publisher = {American Association for the Advancement of Science},
  doi = {10.1126/science.ado6285},
  urldate = {2026-11-25}
}

@article{lloyd1996,
  title = {Universal {{Quantum Simulators}}},
  author = {Lloyd, Seth},
  year = 1996,
  month = aug,
  journal = {Science},
  volume = {273},
  number = {5278},
  pages = {1073--1078},
  publisher = {American Association for the Advancement of Science},
  doi = {10.1126/science.273.5278.1073},
  urldate = {2026-11-25}
}

@article{osborne2006,
  title = {The {{Dynamics}} of {{1D Quantum Spin Systems Can Be Approximated Efficiently}}},
  author = {Osborne, Tobias J.},
  year = 2006,
  month = oct,
  journal = {Physical Review Letters},
  volume = {97},
  number = {15},
  eprint = {quant-ph/0508031},
  pages = {157202},
  issn = {0031-9007, 1079-7114},
  doi = {10.1103/PhysRevLett.97.157202},
  urldate = {2026-11-25},
  archiveprefix = {arXiv}
}

@article{prosen2007,
  title = {Is the Efficiency of Classical Simulations of Quantum Dynamics Related to Integrability?},
  author = {Prosen, Toma{\v z} and {\v Z}nidari{\v c}, Marko},
  year = 2007,
  month = jan,
  journal = {Physical Review E},
  volume = {75},
  number = {1},
  pages = {015202},
  publisher = {American Physical Society},
  doi = {10.1103/PhysRevE.75.015202},
  urldate = {2023-03-16}
}

@book{ran2020,
  title = {Tensor {{Network Contractions}} : {{Methods}} and {{Applications}} to {{Quantum Many-Body Systems}}},
  shorttitle = {Tensor {{Network Contractions}}},
  author = {Ran, Shi-Ju and Tirrito, Emanuele and Peng, Cheng and Chen, Xi and Tagliacozzo, Luca and Su, Gang and Lewenstein, Maciej},
  year = 2020,
  publisher = {Springer Nature},
  doi = {10.1007/978-3-030-34489-4},
  urldate = {2020-12-03},
  copyright = {All rights reserved},
  isbn = {978-3-030-34489-4},
  langid = {english}
}

@article{surace2019a,
  title = {Simulating the Out-of-Equilibrium Dynamics of Local Observables by Trading Entanglement for Mixture},
  author = {Surace, J. and Piani, M. and Tagliacozzo, L.},
  year = 2019,
  month = jun,
  journal = {Physical Review B},
  volume = {99},
  number = {23},
  pages = {235115},
  doi = {10.1103/PhysRevB.99.235115}
}

@misc{taranto2025,
  title = {Higher-{{Order Quantum Operations}}},
  author = {Taranto, Philip and Milz, Simon and Murao, Mio and Quintino, Marco T{\'u}lio and Modi, Kavan},
  year = 2025,
  month = mar,
  number = {arXiv:2503.09693},
  eprint = {2503.09693},
  primaryclass = {quant-ph},
  publisher = {arXiv},
  doi = {10.48550/arXiv.2503.09693},
  urldate = {2026-01-12},
  archiveprefix = {arXiv}
}

@article{taylor2025,
  title = {Wavefunction Branching: When You Can't Tell Pure States from Mixed States},
  shorttitle = {Wavefunction Branching},
  author = {Taylor, Jordan K. and McCulloch, Ian P.},
  year = 2025,
  month = mar,
  journal = {Quantum},
  volume = {9},
  eprint = {2308.04494},
  primaryclass = {quant-ph},
  pages = {1670},
  issn = {2521-327X},
  doi = {10.22331/q-2025-03-25-1670},
  urldate = {2026-11-25},
  archiveprefix = {arXiv}
}

@article{vidal2004,
  title = {Efficient {{Simulation}} of {{One-Dimensional Quantum Many-Body Systems}}},
  author = {Vidal, Guifr{\'e}},
  year = 2004,
  month = jul,
  journal = {Physical Review Letters},
  volume = {93},
  number = {4},
  pages = {040502},
  doi = {10.1103/PhysRevLett.93.040502},
  urldate = {2019-05-14}
}

@article{white1992a,
  title = {Density Matrix Formulation for Quantum Renormalization Groups},
  author = {White, Steven R.},
  year = 1992,
  month = nov,
  journal = {Physical Review Letters},
  volume = {69},
  number = {19},
  pages = {2863--2866},
  doi = {10.1103/PhysRevLett.69.2863},
  urldate = {2012-06-29}
}

@article{white2004,
  title = {Real-{{Time Evolution Using}} the {{Density Matrix Renormalization Group}}},
  author = {White, Steven R. and Feiguin, Adrian E.},
  year = 2004,
  month = aug,
  journal = {Physical Review Letters},
  volume = {93},
  number = {7},
  pages = {076401},
  doi = {10.1103/PhysRevLett.93.076401}
}

@article{vidal2003c,
  title   = {Efficient Classical Simulation of Slightly Entangled Quantum Computations},
  author  = {Vidal, Guifr{\'e}},
  journal = {Physical Review Letters},
  volume  = {91},
  pages   = {147902},
  year    = {2003},
  doi     = {10.1103/PhysRevLett.91.147902}
}

@misc{ouyang2026fast,
  title = {Fast classical simulation of {Fast, accurate, high-resolution simulation of large-scale Fermi-Hubbard models on a digital quantum processor}},
  author = {Ouyang, Xiao-Yu and Chi, Runze and Chan, Garnet Kin-Lic},
  year = {2026},
  eprint = {2608.13805},
  archivePrefix = {arXiv},
  primaryClass = {quant-ph},
  doi = {10.48550/arXiv.2608.13805}
}

@article{banuls2009,
  title = {Matrix Product States for Dynamical Simulation of Infinite Chains},
  author = {Ba{\~n}uls, M. C. and Hastings, M. B. and Verstraete, F. and Cirac, J. I.},
  journal = {Physical Review Letters},
  volume = {102},
  pages = {240603},
  year = {2009},
  doi = {10.1103/PhysRevLett.102.240603}
}

@article{hastings2015,
  title = {Connecting entanglement in time and space: Improving the folding algorithm},
  author = {Hastings, M. B. and Mahajan, R.},
  journal = {Physical Review A},
  volume = {91},
  pages = {032306},
  year = {2015},
  doi = {10.1103/PhysRevA.91.032306}
}

@article{lauchli2008,
  author = {L{\"a}uchli, Andreas M. and Kollath, Corinna},
  title = {Spreading of correlations and entanglement after a quench
           in the one-dimensional Bose-Hubbard model},
  journal = {Journal of Statistical Mechanics: Theory and Experiment},
  volume = {2008},
  number = {05},
  pages = {P05018},
  year = {2008},
  doi = {10.1088/1742-5468/2008/05/P05018}
}

@article{carignano2024rtm,
  title = {Temporal entropy and the complexity of computing the expectation value of local operators after a quench},
  author = {Carignano, Stefano and Ramos Marimon, Carlos and Tagliacozzo, Luca},
  journal = {Physical Review Research},
  volume = {6},
  pages = {033021},
  year = {2024},
  doi = {10.1103/PhysRevResearch.6.033021}
}

@article{ITensor,
	title={{The ITensor Software Library for Tensor Network Calculations}},
	author={Matthew Fishman and Steven R. White and E. Miles Stoudenmire},
	journal={SciPost Phys. Codebases},
	pages={4},
	year={2022},
	publisher={SciPost},
	doi={10.21468/SciPostPhysCodeb.4},
	url={https://scipost.org/10.21468/SciPostPhysCodeb.4},
}

@article{carignano2025itransverse,
  title = {The {ITransverse.jl} library for transverse tensor network contractions},
  author = {Carignano, Stefano},
  journal = {SciPost Physics Codebases },
  pages = {63},
  year = {2026},
  doi = {10.21468/SciPostPhysCodeb.63},
  eprint = {2509.03699},
  archivePrefix = {arXiv},
  primaryClass = {quant-ph}
}

@misc{carignano2025sampled,
  title = {Overcoming the entanglement barrier with sampled tensor networks },
  author = {Carignano, Stefano and Lami, Guglielmo and De Nardis, Jacopo and Tagliacozzo, Luca},
  year = {2025},
  eprint = {2505.09714},
  archivePrefix = {arXiv},
  primaryClass = {quant-ph}
}

@article{carignano2025cft,
  title = {{Loschmidt} echo, emerging dual unitarity and scaling of generalized temporal entropies after quenches to the critical point},
  author = {Carignano, Stefano and Tagliacozzo, Luca},
  journal = {Quantum},
  volume = {9},
  pages = {1859},
  year = {2025},
  doi = {10.22331/q-2025-09-16-1859}
}

@article{banuls2023review,
  title = {Tensor Network Algorithms: A Route Map},
  author = {Ba{\~n}uls, Mari Carmen},
  journal = {Annual Review of Condensed Matter Physics},
  volume = {14},
  pages = {173--191},
  year = {2023},
  doi = {10.1146/annurev-conmatphys-040721-022705}
}

@article{cerezo-roquebrun2025,
  title = {Spatio-temporal tensor-network approaches to out-of-equilibrium dynamics bridging open and closed systems},
  author = {Cerezo-Roquebr{\'u}n, Sergio and Bou-Comas, Aleix and Schneider, Jan T. and L{\'o}pez, Esperanza and Tagliacozzo, Luca and Carignano, Stefano},
  journal = {Frontiers in Quantum Science and Technology},
  volume = {4},
  pages = {1568471},
  year = {2025},
  doi = {10.3389/frqst.2025.1568471},
  eprint = {2502.20214},
  archivePrefix = {arXiv},
  primaryClass = {quant-ph}
}

@article{muller-hermes2012,
  title = {Tensor network techniques for the computation of dynamical observables in one-dimensional quantum spin systems},
  author = {M{\"u}ller-Hermes, Alexander and Cirac, J. Ignacio and Ba{\~n}uls, Mari Carmen},
  journal = {New Journal of Physics},
  volume = {14},
  pages = {075003},
  year = {2012},
  doi = {10.1088/1367-2630/14/7/075003}
}

@article{frias-perez2022,
  title = {Light cone tensor network and time evolution},
  author = {Fr{\'i}as-P{\'e}rez, Miguel and Ba{\~n}uls, Mari Carmen},
  journal = {Physical Review B},
  volume = {106},
  pages = {115117},
  year = {2022},
  doi = {10.1103/PhysRevB.106.115117}
}

@article{lerose2021,
  title = {Influence Matrix Approach to Many-Body {Floquet} Dynamics},
  author = {Lerose, Alessio and Sonner, Michael and Abanin, Dmitry A.},
  journal = {Physical Review X},
  volume = {11},
  pages = {021040},
  year = {2021},
  doi = {10.1103/PhysRevX.11.021040}
}

@article{sonner2021influence,
  title = {Influence functional of many-body systems: Temporal entanglement and matrix-product state representation},
  author = {Sonner, Michael and Lerose, Alessio and Abanin, Dmitry A.},
  journal = {Annals of Physics},
  volume = {435},
  pages = {168677},
  year = {2021},
  doi = {10.1016/j.aop.2021.168677}
}

@article{lerose2023barrier,
  title = {Overcoming the entanglement barrier in quantum many-body dynamics via space-time duality},
  author = {Lerose, Alessio and Sonner, Michael and Abanin, Dmitry A.},
  journal = {Physical Review B},
  volume = {107},
  pages = {L060305},
  year = {2023},
  doi = {10.1103/PhysRevB.107.L060305}
}

@misc{li2026,
  title = {Low {{Rank Structure}} of the {{Reduced Transition Matrix}}},
  author = {Li, Cathy and Bertini, Bruno and Klobas, Katja and Zhou, Tianci},
  year = 2026,
  month = may,
  number = {arXiv:2605.12665},
  eprint = {2605.12665},
  primaryclass = {quant-ph},
  publisher = {arXiv},
  doi = {10.48550/arXiv.2605.12665},
  archiveprefix = {arXiv}
}

@article{foligno2023,
  title = {Temporal {{Entanglement}} in {{Chaotic Quantum Circuits}}},
  author = {Foligno, Alessandro and Zhou, Tianci and Bertini, Bruno},
  year = 2023,
  month = oct,
  journal = {Physical Review X},
  volume = {13},
  number = {4},
  eprint = {2302.08502},
  primaryclass = {cond-mat, physics:hep-th, physics:math-ph, physics:quant-ph},
  pages = {041008},
  issn = {2160-3308},
  doi = {10.1103/PhysRevX.13.041008},
  archiveprefix = {arXiv}
}

@article{strathearn2018efficient,
  title     = {Efficient non-Markovian quantum dynamics using time-evolving matrix product operators},
  author    = {Strathearn, A. and Kirton, P. and Kilda, D. and Keeling, J. and Lovett, B. W.},
  journal   = {Nature Communications},
  volume    = {9},
  pages     = {3322},
  year      = {2018},
  doi       = {10.1038/s41467-018-05617-3},
  url       = {https://doi.org/10.1038/s41467-018-05617-3}
}

@article{keeling2026process,
  title     = {Process Tensor Approaches to
               Non-Markovian Quantum Dynamics},
  author    = {Keeling, Jonathan and
               Stoudenmire, E. Miles and
               Bañuls, Mari-Carmen and
               Reichman, David R.},
  journal   = {Physical Review X},
  volume    = {16},
  pages     = {020502},
  year      = {2026},
  doi       = {10.1103/1ncg-11hz},
  archivePrefix = {arXiv},
  eprint    = {2509.07661}
}

@article{doi2023timelike,
  title   = {Timelike entanglement entropy},
  author  = {Doi, Kazuki and Harper, Jonathan and
             Mollabashi, Ali and Takayanagi, Tadashi and
             Taki, Yusuke},
  journal = {Journal of High Energy Physics},
  volume  = {2023},
  number  = {5},
  pages   = {052},
  year    = {2023},
  doi     = {10.1007/JHEP05(2023)052},
  eprint  = {2302.11695},
  archivePrefix = {arXiv},
  primaryClass  = {hep-th}
}

@article{narayan2024notes,
  title   = {Notes on time entanglement and pseudo-entropy},
  author  = {Narayan, K. and Saini, Hitesh K.},
  journal = {European Physical Journal C},
  volume  = {84},
  pages   = {499},
  year    = {2024},
  doi     = {10.1140/epjc/s10052-024-12855-x},
  eprint  = {2303.01307},
  archivePrefix = {arXiv},
  primaryClass  = {hep-th}
}

@article{mollabashi2021pseudo,
  title   = {Pseudo-Entropy in Free Quantum Field Theories},
  author  = {Mollabashi, Ali and Shiba, Noburo and
             Takayanagi, Tadashi and Tamaoka, Kotaro and
             Wei, Zixia},
  journal = {Physical Review Letters},
  volume  = {126},
  pages   = {081601},
  year    = {2021},
  doi     = {10.1103/PhysRevLett.126.081601},
  eprint  = {2011.09648},
  archivePrefix = {arXiv},
  primaryClass  = {hep-th}
}

@article{parzygnat2023svd,
  title   = {SVD entanglement entropy},
  author  = {Parzygnat, Arthur J. and Takayanagi, Tadashi
             and Taki, Yusuke and Wei, Zixia},
  journal = {Journal of High Energy Physics},
  volume  = {2023},
  number  = {12},
  pages   = {123},
  year    = {2023},
  doi     = {10.1007/JHEP12(2023)123},
  eprint  = {2307.06531},
  archivePrefix = {arXiv},
  primaryClass = {hep-th}
}

@article{Daley2022,
  title   = {Practical quantum advantage in quantum simulation},
  author  = {Daley, Andrew J. and Bloch, Immanuel and Kokail, Christian and Flannigan, Stuart and Pearson, Natalie and Troyer, Matthias and Zoller, Peter},
  journal = {Nature},
  volume  = {607},
  number  = {7920},
  pages   = {667--676},
  year    = {2022},
  doi     = {10.1038/s41586-022-04940-6}
}

@misc{grassi2026strongsimulation1dquantum,
      title={Strong Simulation of 1D Quantum Circuits via Reduced Transition Matrices}, 
      author={Matilde Grassi and Stefano Carignano and Luca Tagliacozzo and Jacopo De Nardis},
      year={2026},
      eprint={2610.02082},
      archivePrefix={arXiv},
      primaryClass={quant-ph},
      url={https://arxiv.org/abs/2610.02082}, 
}

@misc{boucomas2026extractingconformaldataloschmidt,
      title={Extracting conformal data from Loschmidt echoes after critical quenches}, 
      author={Aleix Bou-Comas and Stefano Carignano and Sergio Cerezo-Roquebrún and Esperanza Lopez and Luca Tagliacozzo},
      year={2026},
      eprint={2607.08649},
      archivePrefix={arXiv},
      primaryClass={quant-ph},
      url={https://arxiv.org/abs/2607.08649}, 
}

@article{Banuls2011,
  author  = {Ba{\~n}uls, Mari Carmen and Cirac, J. Ignacio and Hastings, Matthew B.},
  title   = {Strong and Weak Thermalization of Infinite Nonintegrable Quantum Systems},
  journal = {Phys. Rev. Lett.},
  volume  = {106},
  pages   = {050405},
  year    = {2011},
  doi     = {10.1103/PhysRevLett.106.050405},
  eprint  = {1007.3957},
  archivePrefix = {arXiv}
}

@article{Kim2015,
  author  = {Kim, Hyungwon and Ba{\~n}uls, Mari Carmen and Cirac, J. Ignacio and Hastings, Matthew B. and Huse, David A.},
  title   = {Slowest local operators in quantum spin chains},
  journal = {Phys. Rev. E},
  volume  = {92},
  pages   = {012128},
  year    = {2015},
  doi     = {10.1103/PhysRevE.92.012128},
  eprint  = {1410.4186},
  archivePrefix = {arXiv}
}

@article{Lin2017,
  author  = {Lin, Cheng-Ju and Motrunich, Olexei I.},
  title   = {Quasiparticle explanation of the weak-thermalization regime under quench in a nonintegrable quantum spin chain},
  journal = {Phys. Rev. A},
  volume  = {95},
  pages   = {023621},
  year    = {2017},
  doi     = {10.1103/PhysRevA.95.023621},
  eprint  = {1610.04287},
  archivePrefix = {arXiv}
}

@misc{woolls2026matrixproductbeliefpropagation,
      title={Matrix Product Belief Propagation}, 
      author={Gabriel Woolls and Shahin Jahanbani and Adarsh Pashikanti and Matthew T. Fishman and Joseph Tindall and Michael P. Zaletel},
      year={2026},
      eprint={2609.05598},
      archivePrefix={arXiv},
      primaryClass={quant-ph},
      url={https://arxiv.org/abs/2609.05598}, 
}

@article{hartmann2009,
  title     = {Density Matrix Renormalization Group in the Heisenberg Picture},
  author    = {Hartmann, Michael J. and Prior, Javier and Clark, Stephen R. and Plenio, Martin B.},
  journal   = {Phys. Rev. Lett.},
  volume    = {102},
  number    = {5},
  pages     = {057202},
  year      = {2009},
  doi       = {10.1103/PhysRevLett.102.057202}
}

@article{prosen2007b,
  title     = {Operator space entanglement entropy in a transverse Ising chain},
  author    = {Prosen, Toma{\v{z}} and Pi{\v{z}}orn, Iztok},
  journal   = {Phys. Rev. A},
  volume    = {76},
  number    = {3},
  pages     = {032316},
  year      = {2007},
  doi       = {10.1103/PhysRevA.76.032316}
}

@misc{tnorg,
    title        = {{The Tensor Network}},
    howpublished = {\url{https://tensornetwork.org/}}
}

 
\appendix

\section{Comparing with the light-cone method}
\label{sec:cone}

It is interesting to compare our method with the light-cone algorithm proposed in \cite{frias-perez2022}, which attempts to provide an accurate approximation of the left and right influence functionals with an efficient iterative procedure. 
The idea is to build the influence functional $\ket{R(n_T)}$ for a given time $T=n_T dt$ from the one built at the previous timestep, $\ket{R(n_T-1)}$.
Starting from a single timestep, successive applications of the columns of the network extend the length of these temporal MPS, and a truncation keeps the computational cost under control. Rather than the standard density-matrix based truncation, the most efficient prescription so far turned out to be the "hybrid" truncation proposed in \cite{hastings2015}, which amounts to truncating over a symmetric RTM $\sim \ket{R}\bra{R}$. This kind of truncation does not include an operator, so that the resulting influence functional can be reused for computing any expectation value by sandwiching $\braket{L|O|R}$, where $O$ is a column containing the local operator we are interested in.

In the absence of operators, the folded network of Fig.\ref{fig:TN} when contracted from the top collapses to the initial $\rho_0$ since all unitaries cancel. As a consequence, the RTM built from the corresponding influence functional has a trivial rank-1 singular value spectrum when one starts partial tracing from the top of the network. A way to get a non-trivial result is to partial trace the transition matrix starting from the initial state. Since the operator would sit in the last tensor to be updated, the truncation is effectively operator-agnostic, and could be seen as an optimization with respect to the one-site time-evolved density matrix, if the top physical leg of the network was left open. In practice, the truncation is very effective, though as we have seen, our sweeping procedure beats it when longer times are reached. 
A possible explanation goes along similar lines as the discussion in Sec.\ref{sec:truncation}: the cone algorithm builds iteratively the influence functionals at a given time step from the (already truncated) one built for the previous one, but nothing guarantees that a good approximation for $\ket{R(n_T-1)}$ is a good starting point for building  $\ket{R(n_T)}$. By considering the full network, our sweeping procedure instead allows to optimize the result for a given time, with the obvious drawback of having to repeat the sweeping procedure for each $T$. 

One may also wonder whether our sweeping procedure can improve the results of the method when truncating from the initial state. As shown in the main text, we indeed found that sweeping across the network improves the result also in this case, though overall the truncation from the operator side seems to give in general better result, particularly at longer times.

\section{Building and truncating over reduced transition matrices}

We present here two prescriptions for computing the singular values of reduced transition matrices using local quantities. The two become inequivalent as soon as truncation is involved, particularly when non-hermitian objects are involved, but from our numerical experiments on dynamics-related cases they seem to give very similar results.
For concreteness, we name them inspired by the conventions in the \verb|ITensors.jl| package \cite{ITensor} for density-matrix based truncations.

For both methods, we begin by considering two MPS $\bp$ and $\kp$ with physical dimension $d$ and the transition matrix $\T = \kp\bp$. The objective is to obtain a truncated version of either one (or both) which best preserves this quantity.

\subsection{Naive truncation}

This is the prescription introduced in \cite{carignano2024rtm}, see also \cite{carignano2025itransverse} for more details.
 We refer to this truncation as "naive" because for each MPO-MPS application it requires building the full-rank product, then gauge and proceed with the truncation, in the same way as a simple truncation algorithm based on reduced density matrices would involve applying the MPO to the MPS, moving the orthogonality center to one side, and perform SVDs across the various bonds.
 
\begin{figure}
\begin{center}   \includegraphics[width=.48\textwidth]{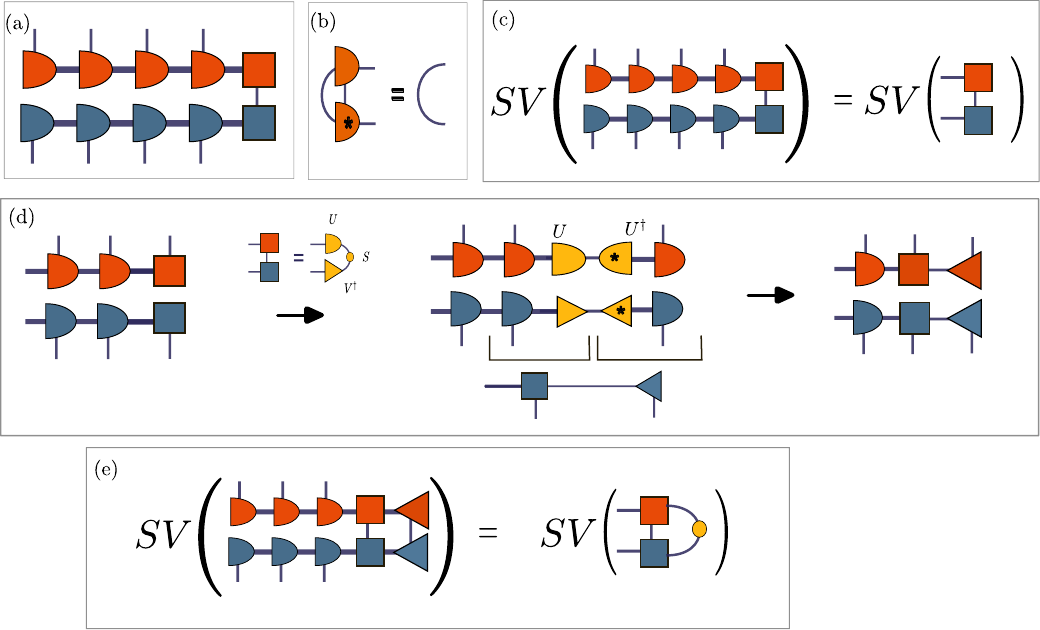}  
\caption{ Recap of the "naive" RTM truncation: (a) we begin by bringing the two MPS entering the RTM in canonical form, with the orthogonality center at the edge we wish to start partial tracing from. (b) Here and in the following we denote the conjugate of a given tensor with the same drawing with an additional $*$. (c) We partial trace starting from the edge: due to the canonical forms, the singular values of the Gram matrix built by the contracted tensors will be the same as the full RTM. We use the isometries resulting from the SVD to truncate the two MPS, and move on to the next site, until we reach the other edge with all sites traced. 
\label{fig:naiveRTMtrunc} }             \end{center}
\end{figure}

 The idea is sketched in Fig.~\ref{fig:naiveRTMtrunc}: we first bring both MPS in their respective canonical forms, so that the orthogonality center lies at the edge we want to begin partial tracing from. Suppose we begin truncating by partial tracing over the last sites (recall that the two directions are inequivalent). We begin contracting the last two tensors over their physical legs: the resulting $\chi_N \times \chi_N$ matrix $M_N$ has the same singular values as $\T_N$, since the two are related via unitaries: ${\rm{svd}}(T_N) = {\rm{svd}}(Q_L M_N Q_R) = {\rm{svd}}(M_N) $. We decompose $M_N = U_N S_N V_N$ and use the resulting isometries to gauge the MPS by inserting $U_N U_N^\dagger$ on the last link of $\kp$ and $V_N V_N^\dagger$ for $\bp$. We can now move on to building the next RTM, contracting the last two sites over the physical legs, performing the SVD of the resulting matrix, inserting the resulting isometries to perform the truncation, repeat until reaching the other edge of the MPS. 

\subsection{RTM truncation} 

\begin{figure}[h]    
\begin{center}     
\includegraphics[width=.48\textwidth]{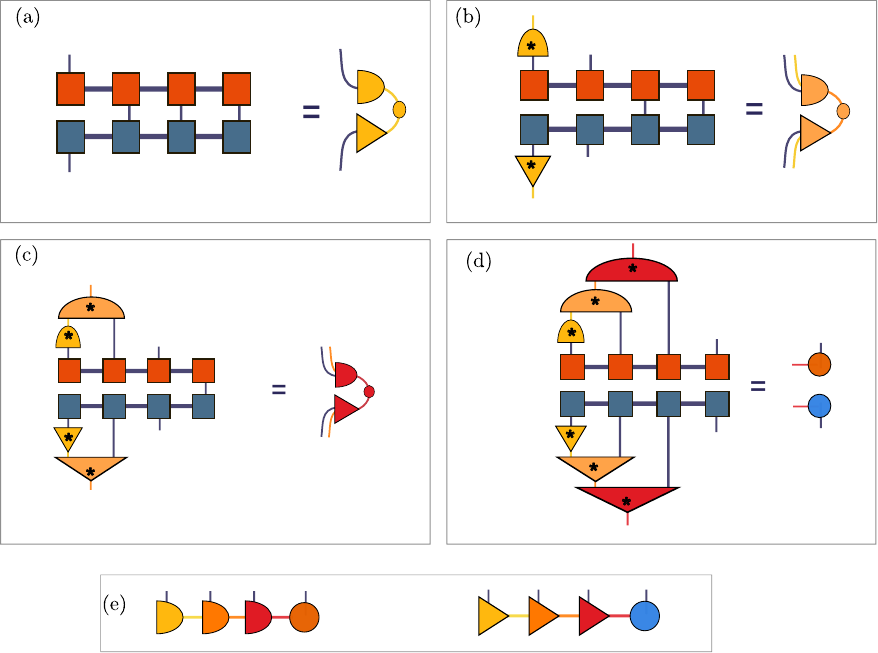}  
\caption{ Schematic view of "RTM" truncation. (a) We begin by building the RTM $\T_1$ by partial tracing all but the first site, and compute its SVD $\T_1 = U_1 S_1 V_1$. $U_1^\dagger$ becomes the first tensor of the truncated $\kp$, $V_1^\dagger$ that of $\bp$. (b) We multiply the open legs of the RTM by the isometries $U_1$ and $V_1$ and open a second pair of physical legs, then perform the SVD $\T_2 = U_2 S_2 V_2$. $U_2^\dagger$ becomes the new second tensor of $\kp$, $V_2^\dagger$ of $\bp$. (c) We keep opening legs and multiplying by the obtained isometries, at each step we obtain a representation of the next RTM in the virtual basis. (d) When we reach the last site, the final product of all the isometries with the opened transition matrix gives the last tensors of the two updated MPS. 
\label{fig:RTMtrunc}    
}                                                                                                                                                                                                                    \end{center}
\end{figure}

As an alternative, less computationally expensive option, we can also construct explicitly the RTM and truncate along the sweep. The algorithm resembles closely the one described in \cite{tnorg}, generalized for our case, and shown in Fig.~\ref{fig:RTMtrunc}. Suppose again we begin truncating by partial tracing over the last sites. We begin by building the reduced transition matrix $\T_1$ by partial tracing everything except the first site. We then perform the SVD decomposition of this $d\times d$ matrix: $\T_1 = U_1 S_1 V_1 $, with the internal dimension $\chi_1$. 
The first tensor for the two updated MPS will be given by the ($d \times \chi_1$) matrices $U_1^\dagger$ and $V_1^\dagger$, respectively. We now construct $\T_2$ by opening the legs of the second MPS tensors, and multiply the tensors of the first sites by $U_1$ and $V_1$, respectively. The resulting RTM $\T_2$ is then $\chi_1 d\times \chi_1 d$, and we proceed doing its SVD
$\T_2 = U_2 S_2 V_2 $, with internal dimension $\chi_2$ matching the number of singular values we keep.
 Now $U_2^\dagger$ and $V_2^\dagger$ will provide the second tensors of the updated MPS, and we proceed to reopen the third leg of the RTM $\T_3$, multiplying the first two pairs of open legs by the isometries $U_2$ and $V_2$, so we end up with a  $\chi_2 d\times \chi_2 d$ matrix, keeping the computational cost always under control. This gauged RTM has the same singular values as the original one, since ${\rm{svd}}(U_1 U_2 \T_3 V_2 V_1) = {\rm{svd}}(\T_3)$ when the $U$ and the $V$ are unitaries. 
 
 We continue until the last site and finally obtain the two updated MPS: $\kp$ gets multiplied by all the $U_i$ we obtained, which act as a change of basis to the virtual (bond) one, resulting in its final updated tensor. The same happens for $\bp$ with the $V_i$.  With environment caching on the partially traced parts, the algorithm is usually more efficient than the "naive" one, particularly if we incorporate directly the application of MPO tensors with the truncation: in this case, there is no need to build a full intermediate representation of the MPO-MPS product before truncation, as compression can be carried out along the way.

\end{document}